\documentclass[sigconf]{acmart}
\setcopyright{none}
\renewcommand\footnotetextcopyrightpermission[1]{}
\acmConference{}{}{}

\usepackage{graphicx}
\usepackage{textcomp}
\usepackage{xcolor}
\usepackage{xspace}
\usepackage{subfig}
\usepackage{enumitem}
\usepackage{multirow}
\usepackage{diagbox}
\usepackage{booktabs}
\usepackage{tikz}
\usepackage{algorithm}
\usepackage[noend]{algpseudocode}
\usetikzlibrary{arrows.meta}
\hypersetup{hidelinks}
\newcommand{\cspinlock}{\mbox{\textsc{C-Spinlock}}\xspace}
\newcommand{\cspinlockx}{\textsc{\underline{C}-Spinlock}\xspace}
\newcommand{\lrm}{\textsc{lrm}\xspace}
\newcommand{\lwh}{\textsc{lwh}\xspace}
\newcommand{\vcap}{\textsc{vcap}\xspace}
\newcommand{\rseq}{\texttt{rseq}\xspace}

\newcommand*\whitecircled[1]{%
  \tikz[baseline=(char.base)]{
    \node[draw=black, line width=0.5pt, fill=white, circle, inner sep=0.35pt, minimum size=1.05em, font=\bfseries\footnotesize] (char) {\textbf{\textcolor{black}{#1}}};
  }%
}

\ifdefined\chgblock\else\newenvironment{chgblock}{\color{blue}}{}\fi

\definecolor{crun}{HTML}{E8E8E8}
\definecolor{ccs}{HTML}{4292C6}
\definecolor{cspin}{HTML}{FDAE6B}
\definecolor{cpre}{HTML}{C0392B}

\definecolor{qfill}{HTML}{EAF2F8}
\definecolor{qedge}{HTML}{3D6E8F}
\definecolor{lfill}{HTML}{F2F2F2}
\definecolor{ledge}{HTML}{707070}
\definecolor{gfill}{HTML}{DEEFE6}
\definecolor{gedge}{HTML}{3F7F5F}

\definecolor{chalt}{HTML}{9E9AC8}  
\definecolor{cmig}{HTML}{5BA87A}

\begin{document}
\pagestyle{plain}

\title{Efficient Spinlocks for Confidential Virtual Machines}

\author{Nickolaos Hatzigeorgiou}
\affiliation{
  \institution{Hofstra University}
  \city{Hempstead}
  \state{NY}
  \country{USA}
}
\email{nhatzigeorgiou1@pride.hofstra.edu}
\author{Mani Tofigh}
\affiliation{
  \institution{Columbia University}
  \city{New York}
  \state{NY}
  \country{USA}
}
\email{mt4022@columbia.edu}
\author{Kenta Ishiguro}
\affiliation{
  \institution{Inria}
  \city{Grenoble}
  \country{France}
}
\email{kenta.ishiguro@inria.fr}
\author{Weiwei Jia}
\affiliation{
  \institution{The University of Rhode Island}
  \city{Kingston}
  \state{RI}
  \country{USA}
}
\email{weiwei.jia@uri.edu}
\author{Xiaoning Ding}
\affiliation{
  \institution{New Jersey Institute of Technology}
  \city{Newark}
  \state{NJ}
  \country{USA}
}
\email{xiaoning.ding@njit.edu}
\author{Jianchen Shan}
\affiliation{
  \institution{Hofstra University}
  \city{Hempstead}
  \state{NY}
  \country{USA}
}
\email{jianchen.shan@hofstra.edu}

\renewcommand{\shortauthors}{Hatzigeorgiou et al.}

\begin{abstract} 

Confidential virtual machines (CVMs) protect tenants from an untrusted host, but this trust inversion breaks how virtualized systems have long handled excessive vCPU spinning under lock-holder and lock-waiter preemption (LHP and LWP). Hardware spin detection is blind or disabled in CVMs, while paravirtualized alternatives depend on cooperation with the untrusted host. We present C-Spinlock, an in-guest queued spinlock that mitigates LHP and LWP without hardware spin detection or paravirtual cooperation. It takes no scheduling hints from the host and discloses no lock state to it. The guest measures the scheduling information it needs itself, stamping the CVM's secure timestamp counter (TSC) to derive three vCPU vitals, and drives two preemption-aware mechanisms with them: lock requester migration, which moves a thread off a soon-to-be-preempted vCPU before it contends for a lock, and lock waiter handling, which halts waiters when their lock holder or predecessor is paused (i.e., residing on a preempted vCPU) and skips paused waiters during lock handoff. The same design extends to user-level spinlocks, a class of spinning that hardware assist has never reached. We implement C-Spinlock in Linux and evaluate it on multi-tenant CVMs under varied contention and CVM sizes. It cuts the waiting cost, the time vCPUs spend spinning, halting and waking in the lock slow path, by up to 95\% and improves performance by up to 15.6$\times$ across workloads.

\end{abstract}


\maketitle

\section{Introduction}

Confidential virtual machines (CVMs) are an emerging confidential computing platform now offered by all major cloud providers~\cite{aws-cvm, gcp-cvm, azure-cvm}. A CVM relies on hardware support (e.g., Intel TDX~\cite{inteltdx} and AMD SEV-SNP~\cite{amdsev}) to encrypt guest memory and CPU state to protect tenants from an untrusted host. This protection carries a tax, and a growing line of work measures and reduces it: I/O must cross explicitly shared bounce buffers, inflating data-path costs~\cite{li2023bifrost}, and guest--host transitions become more expensive because they pass through an intermediary such as the TDX module~\cite{yan2023performance, qiu2024price, misono2024confidential, niroula2026performance}. This paper continues this agenda for a cost that has received little attention: \textit{thread synchronization}, a basic building block for high-performance concurrent applications.

\begin{figure}[t]
\setlength{\abovecaptionskip}{3pt}
\setlength{\belowcaptionskip}{0pt}
\centering
\includegraphics{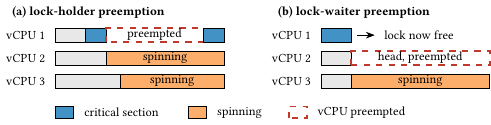}
\caption{The two spinlock failure modes.}
\label{fig:lhp-lwp}
\end{figure}

We address excessive virtual CPU (vCPU) spinning caused by spinlocks inside CVMs. On an overcommitted host, the hypervisor time-shares physical cores among more vCPUs than it has, and it may preempt a vCPU at any moment, including while a thread on that vCPU holds a spinlock. Critical sections that take microseconds on bare metal then stretch across host scheduling intervals of milliseconds: every waiter spins wastefully until the holder's vCPU runs again. This is the lock-holder preemption (LHP) problem (Figure~\ref{fig:lhp-lwp}a)~\cite{uhlig2004towards}. Queue-based locks such as Linux's qspinlock~\cite{qspinlock} add a second failure mode. Because they grant the lock in FIFO order, a release hands the lock to one designated successor; if that successor's vCPU is preempted, the lock sits free yet unclaimed, and every waiter behind it stalls. This is the lock-waiter preemption (LWP) problem (Figure~\ref{fig:lhp-lwp}b)~\cite{ouyang2013preemptable, kashyap2016opportunistic}. 

\subsection{Why Existing Remedies Fail in CVMs}

Two families of remedies exist for traditional VMs, and neither survives the move to CVMs. The \underline{first} is hardware spin detection: Intel Pause-Loop Exiting (PLE)~\cite{intelsdm} and AMD Pause Filtering (PF)~\cite{amdapm} interrupt a vCPU that executes a long PAUSE loop, and the hypervisor then performs a \textit{directed yield}: it deschedules the spinning vCPU and boosts a sibling vCPU likely to be the preempted lock holder~\cite{shan2016apples, ishiguro2023revisiting}. Because the hypervisor cannot see the guest's locks, it infers the holder from saved vCPU state: a sibling preempted while executing in kernel mode likely holds a kernel spinlock; a sibling that has itself pause-exited recently is deprioritized. This hardware remediation, however, goes blind in CVMs. In an SEV-SNP guest, the PF exit still fires, but an intercepted PAUSE is an automatic exit that exposes no guest register state~\cite{amdapm}. Consequently, the hypervisor cannot tell a plausible holder~\cite{kvmpfcpl}. The TDX module disables PLE for production TDX guests altogether~\cite{tdx-module-spec}, leaving them to rely on a hypervisor-provided hypercall service that, as we discuss next, cannot be safely trusted by CVMs.

The \underline{second} family is paravirtualization (PV), in which the guest cooperates with the hypervisor. Linux's pvqspinlock~\cite{long2015pvqspinlock} halts a long-spinning waiter's vCPU and lets the unlocker wake the successor's vCPU through hypercalls; its enhanced variant~\cite{waitearly} stops spinning early when the previous node's vCPU is preempted~\cite{vcpu-is-preempted}. eCS marks critical sections so the hypervisor briefly defers preempting a vCPU inside one~\cite{ecs-atc18}, and I-Spinlock has the hypervisor expose each vCPU's remaining timeslice so the guest only acquires a lock it can finish in time~\cite{ispinlock-eurosys17}. However, these designs consume the hypervisor's claims about its own scheduling, which an untrusted host can fabricate to steer guest decisions. Intel's guest-hardening guidance takes the same position, treating certain KVM PV features as untrusted~\cite{tdx-guest-hardening}. eCS additionally announces to that host exactly when the guest enters a critical section, a timing signal that recent attacks on CVMs exploit~\cite{wilke2024tdxdown, schluter2024heckler}. A CVM thus runs pvqspinlock in its bare form: it halts on a fixed spin budget, cannot tell whether a holder's or waiter's vCPU is preempted (in a TDX guest, \texttt{vcpu\_is\_preempted} always reports \textit{running}~\cite{tdx-guest-hardening}), and still hands the lock to a waiter on a preempted vCPU, so excessive spinning persists~(\S\ref{sec: motivation}). 

\subsection{This Paper}

We present \cspinlockx, a practical in-guest design that mitigates excessive spinning in \underline{C}VMs \textit{without} hardware spin detection or paravirtual cooperation. It takes \textit{no} scheduling hints from the host and discloses \textit{no} lock state to it. \cspinlock keeps qspinlock's queue and adds two mechanisms. \whitecircled{1} \textit{Lock Requester Migration} (\lrm) prevents LHP and LWP: when a thread is about to request a lock on a vCPU that will soon be preempted, the guest migrates it while it is still preemptible, before it starts spinning or enters the critical section, to a fresher, higher-capacity vCPU that is more likely to keep running through the wait and the critical section. 
\whitecircled{2} \textit{Lock Waiter Handling} (\lwh) limits the damage when prevention fails. A waiter halts its vCPU once the thread ahead of it (the holder for the head waiter and the predecessor for other waiters) is \textit{paused}, i.e., on a preempted vCPU; a releaser skips a bounded number of paused waiters, preserving long-run fairness; and when no queued waiter can take the free lock at once, a newly arriving thread may take it directly. \smallskip

\noindent \textbf{Challenges.} \lrm and \lwh need the vCPU scheduling information that the untrusted host must not supply. \cspinlock measures it in the guest, with the one clock a CVM can trust: the secure time stamp counter (TSC), whose
rate and offset the host cannot alter after guest creation~\cite{amdapm, tdx-module-spec}. Stamping the TSC yields three vCPU \textit{vitals}. \whitecircled{1} Generic 
vitals: a vCPU stamps on every scheduler
tick, and a stale stamp reveals a preemption. They let us run
\vcap~\cite{guo2025optimizing} in CVMs to measure a vCPU's capacity and typical
active period, from which \lrm predicts its time to preemption. \vcap
periodically keeps a vCPU busy and accounts for the time it is involuntarily
off-CPU, which it originally reads from the steal time reported by the
host~\cite{ayodele2015performance}. Steal time is untrusted in an SEV-SNP guest and 
absent in a TDX guest~\cite{tdx-guest-hardening}; generic vitals derive it inside the guest instead, within 5.6\% of the host's accounting~(\S\ref{sec:eval:vitals}). \whitecircled{2} Waiter vitals: a spinning
waiter refreshes its stamp in its spin loop, so its silence reveals a
preemption almost at once. \whitecircled{3} Holder vitals: a holder cannot stamp while doing useful work, so it instead records when it enters the critical section and is deemed preempted once the section
runs far longer than it would uninterrupted. These two vitals drive \lwh. \smallskip

\noindent \textbf{Beyond kernel spinlocks.} The same mechanisms repair a
problem that predates CVMs: \textit{user-level spinlocks}. Unlike kernel
critical sections, user critical sections can be preempted at any time, and the
community is building relief on bare metal. \textit{Adaptive spinning} uses the
restartable-sequences (\rseq) shared page to let a waiter see whether the
holder is running and block when it is not~\cite{lwn-adaptive-spin}, and
\textit{deferred preemption} lets a thread inside a critical section ask the
scheduler to briefly postpone preempting it~\cite{lwn-deferred-sched}. Neither
suffices in a VM: both watch the guest scheduler, not the hypervisor that
preempts the vCPU underneath. Hardware assist never reaches user space either,
since Intel's PLE, for example, detects spinning only at privilege
level~0~\cite{schildermans2021virtualization}, and paravirtual plumbing would
reintroduce the untrusted host cooperation we set out to avoid. \cspinlock
closes this gap naturally. The guest shares the vCPU scheduling information it
already measures with user threads, so \lrm adds only a system call to migrate
a thread, and because \texttt{RDTSC} is unprivileged, the same vitals that
drive \lwh work in user space. \smallskip

\noindent \textbf{Summary.} This paper makes the following contributions. 

\begin{itemize} [leftmargin=1.2em, itemsep=2pt, topsep=2pt]
\item We show that workloads in Intel TDX and AMD SEV-SNP guests suffer excessive vCPU spinning from LHP and LWP, for kernel and user-level spinlocks alike, and explain and measure why neither hardware spin detection nor paravirtual cooperation helps~(\S\ref{sec: motivation}).

\item We design \cspinlock, an in-guest spinlock that prevents LHP and LWP
with \lrm and limits their damage with \lwh, both driven by vitals the guest
measures on the secure TSC: no hardware assist, no scheduling hints from the host, no lock state disclosed to it; as a byproduct, the vitals make \vcap usable in
CVMs~(\S\ref{sec:design}).

\item We implement \cspinlock in x86 Linux, extend it to user-level spinlocks,
and evaluate it on multi-tenant CVMs under varied contention and CVM sizes, where it cuts the waiting cost by up to 95\% and improves
performance by up to 15.6$\times$~(\S\ref{sec:eval}).

\end{itemize}

\section{Background and Motivation}
\label{sec: motivation}
 
\subsection{Spinlocks in Traditional VMs}
\label{sec: bg-traditional}
 
\begin{figure}[h]
\setlength{\abovecaptionskip}{3pt}
\setlength{\belowcaptionskip}{0pt}
\centering
\includegraphics{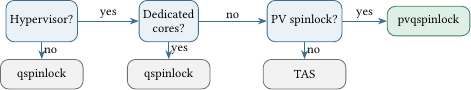}
\caption{How Linux selects a spinlock implementation.}
\label{fig:lock-selection}
\end{figure}

Linux picks a spinlock implementation based on whether it runs on a hypervisor and what the hypervisor offers (Figure~\ref{fig:lock-selection}).

\noindent \textbf{Native qspinlock.} Without a hypervisor, Linux uses qspinlock~\cite{qspinlock}. A contending thread appends a per-CPU node to a queue and 
spins on its own node's \texttt{locked} field, a private cache line. On release, the holder hands the lock to exactly one designated successor, the next node in the queue. This gives FIFO fairness and keeps cache traffic flat as contention grows, which is why it replaced ticket locks on large machines. Linux takes the same path when the hypervisor advertises that the vCPUs have
dedicated cores and will not be preempted~\cite{kvm-hints}. \smallskip 
 
\noindent \textbf{Test-and-set fallback.} If the hypervisor advertises neither
dedicated cores nor PV spinlock support, Linux abandons the queue: the slow path
degrades to a test-and-set (TAS) loop that retries \texttt{cmpxchg} with PAUSE
between attempts~\cite{virt-spinlock-src}. The reason is LWP: a queued release
targets one successor, so one preempted waiter stalls every thread behind it,
whereas TAS has no queue. The price is fairness and scalability, since all
waiters spin on one cache line. LHP remains, and the guest relies on hardware
detection: PLE~\cite{intelsdm} and PF~\cite{amdapm} count PAUSE executions and
force a VM exit once a vCPU spins past a configured window, and the hypervisor
answers with a directed yield to a sibling vCPU that is a plausible holder,
such as one preempted in kernel mode. \smallskip
 
\noindent \textbf{Paravirtual qspinlock.} With PV spinlock support, Linux
keeps the queue and adds a blocking protocol~\cite{long2015pvqspinlock}. A
queued waiter spins on its node for a bounded budget, \texttt{SPIN\_THRESHOLD}
iterations. When the budget expires, it marks itself \textit{halted} and calls
\texttt{pv\_wait}, which halts its \textit{vCPU}; the \textit{thread} is never
descheduled and, to the guest scheduler, keeps running on that vCPU. On
release, the unlocker calls \texttt{pv\_kick} to make the successor's vCPU
runnable again. Two refinements follow. \whitecircled{1} \textit{Early Halt}: a
waiter halts before its budget expires if its predecessor has halted.
\whitecircled{2} \textit{Lock Steal}: an arriving thread that has not yet
queued may take a free lock directly, which keeps the lock from sitting idle
while the head waiter is halted or still waking. 
Hardware detection stays active on this path
and, under overcommitment, often fires long before the budget of $2^{15}$
iterations expires. The two interleave: the spin counter survives each exit,
and the directed yield that follows often deschedules the waiter's vCPU until
the holder has released, so the waiter returns without ever halting.
 
\subsection{Spinlocks in CVMs}
\label{sec: bg-cvm}
 
\subsubsection{Both remedies go blind}
\label{sec: bg-blind}
 
A CVM inverts the trust relationship that both remedies assume. Hardware and
trusted firmware encrypt the guest's memory and CPU state, so the hypervisor
still schedules the vCPUs but can no longer read them. Intel calls such a guest
a \textit{Trust Domain} (TD). \smallskip
 
\noindent \textbf{Hardware spin detection no longer helps.} On Intel, the TDX
module permits PLE only for TDs built in debug mode, so a production TD never
takes a pause exit~\cite{tdx-module-spec}. On AMD, PF interception survives,
since its controls live in the unencrypted part of the control
structure~\cite{amdapm}, but the choice of whom to boost does not: the exit
exposes no guest register state, and the guest's privilege level and
instruction pointer are encrypted, so the hypervisor cannot evaluate the
heuristic that identifies a plausible holder~\cite{kvmpfcpl}. The exit still
costs a vCPU switch; it no longer buys a good decision. \smallskip

\noindent \textbf{Paravirtual spinlocks lose their information.} The blocking
protocol still works, since halting and waking a vCPU need no guest state. What
the guest loses is the ability to tell whether a thread is \textit{paused}: in
a TD, the structures that carry vCPU preemption information are never shared
between the host and the guest~\cite{tdx-guest-hardening}. 
That information would let both
refinements reach further: \textit{Early Halt} could stop the head waiter from
spinning on a preempted holder, mitigating LHP, and \textit{Lock Steal} could
let a live waiter take a lock whose release skipped a paused head waiter,
mitigating LWP. Neither is possible in a CVM, where the information is absent
or, if the host delivers it, untrusted. Both the wait and release paths are
blind. \smallskip
 
\subsubsection{Assessment}
\label{sec: bg-experiments}

We validate this analysis on both Intel and AMD, with benchmarks and settings detailed in \S\ref{sec:eval}. \smallskip
 
\noindent \textbf{Hardware spin detection.} To isolate the effect of hardware
detection, we place every guest on the TAS fallback and compare two
configurations: in the \textit{contended} one, a CVM's 16 vCPUs are pinned to 16
cores shared with a second 16-vCPU CVM running sysbench~\cite{sysbench}; in the
\textit{dedicated} one, the CVM runs alone on those cores. We run vips from
PARSEC~\cite{bienia2008parsec}, a suite often used in studies of excessive vCPU
spinning~\cite{shan2016apples, ishiguro2021mitigating}, measure host pause
exits and guest spin time, and repeat with traditional VMs as a reference.

\begin{table}[h]
\setlength{\abovecaptionskip}{3pt}
\setlength{\belowcaptionskip}{0pt}
\setlength{\tabcolsep}{3.5pt}
\setlength{\heavyrulewidth}{0.8pt}
\setlength{\lightrulewidth}{0.5pt}
\centering
\footnotesize
\caption{Host pause exits (k) and guest spin time (s).}
\label{tab:hw-detection}
\begin{tabular}{l cc cc cc cc}
\toprule
 & \multicolumn{4}{c}{\textbf{Traditional VM}} & \multicolumn{4}{c}{\textbf{CVM}} \\
\cmidrule(lr){2-5} \cmidrule(lr){6-9}
 & \multicolumn{2}{c}{Dedicated} & \multicolumn{2}{c}{Contended}
 & \multicolumn{2}{c}{Dedicated} & \multicolumn{2}{c}{Contended} \\
 & Exits & Spin & Exits & Spin & Exits & Spin & Exits & Spin \\
\midrule
Intel & 0.50 & 0.43 & 100.4 & 14.4 & 0    & 1.05 & 0    & 201.5 \\
AMD   & 0.39 & 1.72 & 31.8 & 25.5 & 0.87 & 1.60 & 171.6 & 173.8  \\
\bottomrule
\end{tabular}
\end{table}

Without contention, every guest spins less than 2\,s
(Table~\ref{tab:hw-detection}), so the differences under contention come from
the remedy. In traditional VMs, contention raises pause exits 80--200$\times$
and spin time to 14--26\,s: hardware detection does 
not remove LHP and LWP, but it
bounds the spinning they cause. Neither CVM keeps that bound. The TDX guest
records no pause exits, confirming that PLE is disabled in a production TD, and
spins for 202\,s, 14$\times$ as long as the traditional VM. The SEV-SNP guest
takes 5.4$\times$ as many exits as the traditional VM, yet spins 6.8$\times$ as
long: the exits still fire, but the directed yield no longer finds the holder,
so the waiter spins on, exits again, and pays for more exits while getting less
remedy. \smallskip
 
\noindent \textbf{Paravirtual spinlocks.} We then enable pvqspinlock under a milder, 
more realistic noisy neighbor: a 16-vCPU CVM shares 16 cores with another whose sysbench load keeps only half of its vCPUs busy. We compare TAS, pvqspinlock, and \cspinlock,
which marks the headroom that existing remedies leave unclaimed, on 
ebizzy~\cite{ebizzy}, a benchmark often used in LHP and LWP studies~\cite{shan2016apples, ispinlock-eurosys17}, and on extend-sched~\cite{lwn-rseq-microbench}, a user-level spinlock benchmark
that no existing remedy reaches. We report throughput normalized to TAS.

\begin{figure}[h]
\setlength{\abovecaptionskip}{3pt}
\setlength{\belowcaptionskip}{0pt}
\centering
\includegraphics[width=0.63\columnwidth]{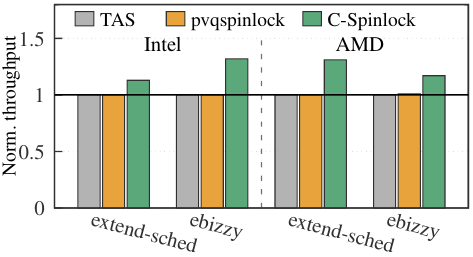}
\caption{Throughput normalized to TAS under a noisy neighbor.}
\label{fig:pv-throughput}
\end{figure}

On ebizzy (Figure~\ref{fig:pv-throughput}), pvqspinlock merely matches TAS on
both platforms: it halts only after a fixed spin budget and cannot see vCPU
preemption, so it addresses neither LHP nor LWP. \cspinlock outperforms it by
32\% on Intel TDX and 16\% on AMD SEV-SNP. On extend-sched, TAS and
pvqspinlock perform the same, since neither touches a user-level lock, while
\cspinlock gains 13\% on TDX and 31\% on SEV-SNP, a gap no existing remedy
addresses.

\section{The \cspinlock Approach}
\label{sec:design}

\noindent \textbf{Overview.} \cspinlock builds on pvqspinlock, keeping its
queue, spin budget, and halt-and-kick protocol (\S\ref{sec: bg-traditional}),
and mitigates LHP and LWP from inside the CVM. It first tries prevention: \lrm
(\S\ref{sec:design:lrm}) migrates a thread about to request a lock on a
\textit{dying} vCPU, one soon to be preempted, to a vCPU with enough
time left to wait for the lock and complete the critical section. When
prevention fails, \lwh (\S\ref{sec:design:lwh}) extends pvqspinlock's early
halt and lock steal to paused threads: waiters halt behind a paused thread,
and a newcomer may take a free lock that no queued waiter can take at once. It
also adds lock skip, passing the lock over paused waiters on release.
Both rely on three \textit{vitals} stamped with the secure TSC
(\S\ref{sec:design:vitals}); \S\ref{sec:design:user} extends the design to
user-level spinlocks.

\subsection{\lrm: Lock-Requester Migration}
\label{sec:design:lrm}

\begin{figure}[h]
\setlength{\abovecaptionskip}{5pt}
\setlength{\belowcaptionskip}{0pt}
\centering
\scalebox{1}
{
\includegraphics{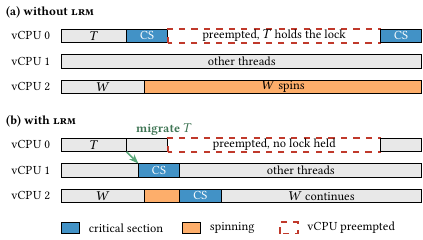}
}
\caption{\small \lrm moves a lock requester off a dying vCPU.}
\label{fig:lrm}
\end{figure}

Directed yield gives the core a spinning vCPU was wasting to the vCPU most
likely running the preempted holder. \lrm pursues the same goal but acts before
LHP occurs. In Figure~\ref{fig:lrm}a, thread $T$ enters its critical section on
vCPU~0 just before the host preempts it, and waiter $W$ spins throughout. In Figure~\ref{fig:lrm}b, \lrm moves $T$ to vCPU~1 when it requests the lock.
The critical section finishes there, so $W$ acquires the lock shortly after,
and the later preemption of vCPU~0 stalls no lock. 
The migration is performed by the guest scheduler and needs neither a host
scheduling decision nor a vCPU switch. \lrm also differs from the delayed preemption
used by eCS~\cite{ecs-atc18}, which extends a vCPU's timeslice at the expense
of other VMs' vCPUs. \lrm prolongs no vCPU's runtime; it moves the critical
section to a vCPU that already has time.

\noindent \textbf{Why migrate before acquisition?} A thread cannot be migrated
inside a critical section, where preemption is disabled. \lrm therefore acts at
the moment a thread requests a lock, before it spins or enters the critical
section, while it is still schedulable. Not every requester can move even then: 
one that requests the lock in a non-preemptible context, such as a nested acquisition
under an outer lock, must stay, as must a thread bound to a single CPU, such as
a per-CPU kernel thread or a user thread pinned by affinity. 
To gauge how often pre-lock migration is possible, we profile the
lock-requesting threads of workloads sensitive to LHP and LWP; as
Table~\ref{tab:workloads} shows, 93\% of them are migratable on average. \smallskip

\noindent \textbf{When and where to migrate?} Migration has a cost, so \lrm pays it only
when it helps, using three \textit{gates}. \whitecircled{1} \textit{Capacity.}
\lrm considers only requesters on vCPUs that receive under 90\% of their core,
as reported by \vcap~\cite{guo2025optimizing}; on a vCPU that receives more,
preemption, and thus LHP and LWP, is unlikely. \whitecircled{2} \textit{Time
left.} \lrm migrates only if the current vCPU will be preempted too soon for
the requester to wait for the lock and finish the critical section. With
$\overline{A}$, the exponentially weighted moving average (EWMA) of the vCPU's
active-period length from \vcap, and $t_{\mathit{res}}$, the time the vCPU last
resumed from preemption or idle, the predicted time to preemption is
\begin{equation}
\mathit{TTP} = \overline{A} - (\mathit{now} - t_{\mathit{res}}),
\end{equation}
and \lrm migrates when
\begin{equation}
\label{equ: ttp}
\mathit{TTP} < w + c_{\min} + \delta,
\end{equation}
where $c_{\min}$, the lock's \textit{unpreempted critical-section time}, is the
shortest critical section observed on the lock: not every critical section is
preempted, so the shortest approximates the undisturbed length. The allowance
$w$ covers only the spin part of the wait: a queued waiter spins for at most
the spin budget before halting, so the requester is exposed to preemption for
at most the budget plus its critical section, however long it waits. We set $w$
to the time the budget takes, 1.5\,ms in our measurements. A requester
preempted during that wait would become a paused waiter that stalls those
behind it, so covering the wait lets \lrm prevent LWP as well as LHP. The
margin $\delta$ absorbs prediction error and migration time: the host may
preempt earlier than the average active period predicts, a critical section
usually runs longer than $c_{\min}$, and a migration must finish before the
source vCPU is preempted. We set $\delta$ to 1\,ms, an upper bound on both in
our measurements. \whitecircled{3} \textit{Concurrency.} 
\lrm caps concurrent migrations at
half the vCPU count, since each needs both a dying source and a healthy
destination. For the destination, \lrm prefers a vCPU with more 
capacity than the current
one and requires its $\mathit{TTP}$ to exceed the current vCPU's plus an
allowance for the migrated thread's wakeup latency, set to 1.5\,ms
(Table~\ref{tab:params}). Idle vCPUs are deprioritized: 
the host scheduler can take several milliseconds to reschedule it,
delaying the migration further. To avoid piling migrants onto a few healthy vCPUs, 
each search starts after the vCPU chosen last.

\subsection{\lwh: Lock-Waiter Handling}
\label{sec:design:lwh}
 
\begin{figure}[h]
\setlength{\abovecaptionskip}{3pt}
\setlength{\belowcaptionskip}{0pt}
\centering
\includegraphics{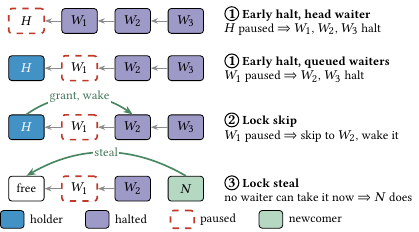}
\caption{\lwh by waiter role. Gray arrows show queue order.}
\label{fig:lwh}
\end{figure}

\lwh handles a waiter according to its role (Figure~\ref{fig:lwh}).
\whitecircled{1} \textit{Early halt for the head waiter and queued waiters.}
\lrm cannot always prevent LHP or LWP, for example when every vCPU is heavily
contended and no healthy destination exists. When the head waiter's check of
the \textit{holder vitals} (\S\ref{sec:design:vitals}) shows the holder is
paused, it halts its vCPU instead of spinning; the
holder wakes it on release. Likewise, each queued waiter checks its
predecessor's \textit{waiter vitals}, marks the predecessor paused when they go
stale, and halts. A queued waiter spins on its own node and cannot see the
holder, so its predecessor is the only paused thread it can observe; without
this rule, a paused holder or head waiter would leave every waiter behind
spinning until its budget expired. \whitecircled{2} \textit{Lock skip for
queued waiters.} The releaser skips paused waiters, which are marked and
requeued, and passes the lock to the first waiter that is not paused, waking it
if it has halted. At most 4 waiters are skipped per release, which bounds the
fairness cost. KVM keeps such a handoff moving by boosting the queue head's
vCPU~\cite{kvm-boost-queue-head}; lock skip instead passes over paused waiters
inside the guest, without a host that sees the queue. \whitecircled{3} \textit{Lock steal for newcomers.} A thread that has
not yet queued may take the lock when it is free and no queued waiter can take
it at once, because that waiter is paused or still waking. pvqspinlock forbids
stealing while the head waiter spins, even if it was preempted mid-spin; \lwh
allows it in exactly that case. 

\noindent \textbf{Does early halt cascade?} Yes, by design. A halted waiter
counts as ready and is never skipped, so the waiters behind it cannot take the
lock first, and spinning behind it only wastes cycles; pvqspinlock halts in the
same case. A pvqspinlock patch that let a waiter halt on a preempted
predecessor was reverted because such cascades hurt
performance~\cite{revert-waitearly}, but the cost came from two sources that
\lwh removes. First, \texttt{vcpu\_is\_preempted} reported any descheduling
however short, so cascades began even when the lock was about to be free;
\lwh halts only on a stall that has lasted $\tau_w$
(\S\ref{sec:design:vitals}), which millisecond-level preemption makes likely to
last much longer. Second, each handoff then went to a halted waiter, and the
lock sat idle while it woke: a head waiter preempted mid-spin still appeared
ready, so newcomers queued instead of taking the lock. In \lwh, a head waiter
marked paused no longer counts as ready, so a newcomer may take the free lock
while a halted waiter wakes, and the lock keeps moving. \smallskip
 
\noindent \textbf{Can every waiter halt?} A vCPU can always halt with
\texttt{HLT}, but another vCPU cannot always wake it. A waiter with interrupts
enabled is woken by a plain inter-processor interrupt (IPI). A waiter that
queued with interrupts disabled cannot be, since a pending maskable IPI does
not resume a vCPU halted with interrupts off. For this waiter, \texttt{pv\_kick}
(\S\ref{sec: bg-traditional}) invokes KVM's \texttt{KVM\_HC\_KICK\_CPU}
hypercall~\cite{kvm-hc-kick}, which makes the target vCPU runnable regardless
of its interrupt state. The hypercall is available only if the host advertises
\texttt{KVM\_FEATURE\_PV\_UNHALT}~\cite{kvm-cpuid}; otherwise, such a waiter
must not halt and keeps spinning. Using \texttt{pv\_kick} does not weaken the
trust model: it reveals no lock state and conveys no host claim, and Intel's
hardening guidance rates it a denial-of-service risk only~\cite{tdx-guest-hardening}.
Finally, a nested-lock waiter never halts, since that would stall the outer
critical section.

\subsection{vCPU Vitals}
\label{sec:design:vitals}

\begin{figure}[h]
\setlength{\abovecaptionskip}{5pt}
\setlength{\belowcaptionskip}{0pt}
\centering
\includegraphics{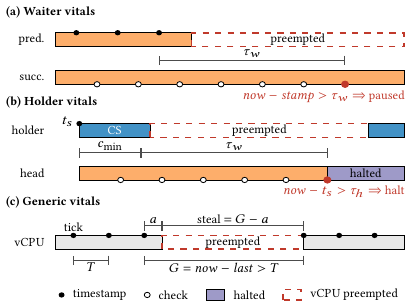}
\caption{The three vitals, all stamped with the secure TSC.}
\label{fig:vitals}
\end{figure}

\cspinlock must tell reliably, without host hints, whether a vCPU is
preempted. Its key idea is time stamping: a running vCPU stamps a timestamp,
and a stale stamp means it is not running. The time source is the TSC, the one
clock a CVM can trust: TDX fixes the TSC frequency and offset, identically for
all vCPUs, when a TD is created~\cite{tdx-module-spec}, and SEV-SNP offers the
same guarantee through Secure TSC~\cite{amdapm}, whereas the host can change
how the guest reads host-maintained clocks such as \textit{kvmclock}. How a
vCPU stamps, and when a stamp counts as stale, depends on its role, giving
three vitals (Figure~\ref{fig:vitals}).

\noindent \textbf{Waiter vitals.} A spinning waiter stamps inside its spin
loop, and its successor checks the stamp inside its own
(Figure~\ref{fig:vitals}a), both every 128 iterations. When the stamp is older than a staleness threshold $\tau_w$ of about
$150\,\mu\text{s}$ (\S\ref{sec:eval:sens}), the successor marks the predecessor
paused and halts, and a releaser that reaches the paused predecessor skips it
and removes it from the queue; once resumed, a waiter clears its mark and, if
skipped, requeues. Sparse stamping limits cache-line traffic 
between the two waiters, and the threshold filters out short preemptions from
brief host activity, which a binary hint such as \texttt{vcpu\_is\_preempted}
cannot express. The threshold also sets a trade-off. A halt costs the halt, the
wakeup, and the delay the wakeup adds to the handoff, while the spin it saves
is capped by the budget, after which a waiter halts anyway; on a stall that
outlasts the budget, an early halt therefore costs nothing extra and only saves
spin. A small $\tau_w$ saves the most spin on such stalls, but on a short stall
it saves only what little of the stall remains and pays a halt and a wakeup
that spinning would have avoided. A large $\tau_w$ halts only on stalls that
are almost certainly long but leaves little of the budget to save. 
\smallskip

\noindent \textbf{Holder vitals.} A holder cannot stamp while doing useful work 
in its critical section,
so it records only the time $t_s$ at which it enters the critical section. The
head waiter checks it at the waiter-vitals cadence and halts when
$\mathit{now}-t_s$ exceeds $\tau_h = c_{\min} + \tau_w$, with $c_{\min}$ as in
Eq.~\ref{equ: ttp} (Figure~\ref{fig:vitals}b): the critical section, and thus
the holder's vCPU, has then been preempted. The $\tau_w$ margin filters short
preemptions, so ordinary variation in critical-section length never triggers a
halt. \smallskip

\noindent \textbf{Generic vitals.} \vcap is an in-guest prober that keeps vCPUs
busy at intervals while accounting for the time they are involuntarily
off-CPU, yielding each vCPU's capacity and active-period EWMA. It relies on
host-reported steal time~\cite{ayodele2015performance} and preemption
status~\cite{vcpu-is-preempted}, which CVMs lack or cannot trust; generic
vitals supply both. During \vcap's sampling periods, each vCPU stamps on every
scheduler tick of period $T$ (1\,ms in our setting). A vCPU that finds a gap
$G = \mathit{now}-\mathit{last} > T$ at a tick knows it was preempted since its
last tick (Figure~\ref{fig:vitals}c) and estimates the steal time as
\begin{equation}
\label{eq: steal}
\mathit{steal} = G - T/2.
\end{equation}
The subtracted term estimates the unknown time $a$ the vCPU ran after its last
stamp before being preempted; the missed tick arrives as soon as the vCPU
resumes, so $G = a + \mathit{steal}$. If preemption is independent of tick
phase, $a$ is uniform on $[0,T)$, and $T/2$ minimizes both the mean squared
and the worst-case error; it is also unbiased, so errors cancel as steal time
accumulates. Uniformity holds exactly for preemptions longer than a tick, which
covers the multi-millisecond host intervals of interest, and our
estimate stays within 5.6\% of the host's accounting (\S\ref{sec:eval:vitals}). A preemption that
ends before the next tick goes uncounted, which is the filtering we want.

\subsection{Extending to User-Level Spinlocks}
\label{sec:design:user}
 
We demonstrate the extension on extend-sched~\cite{lwn-rseq-microbench},
whose lock is a typical user-level spinlock: a single lock word that threads
acquire with an atomic test-and-set and spin on, with no queue, so the
extension is not specific to one lock design. Everything \cspinlock needs
remains available in user space: the TSC is readable with an unprivileged
instruction, and the kernel shares each vCPU's capacity, EWMA active period,
and last resume time. What changes is how a thread acts: it enters the kernel
through a system call to migrate, and it sleeps rather than halting its vCPU
(Algorithm~\ref{fig:ug-spinlock}).

\begin{algorithm}[h]
\caption{\small A user-level spinlock extended with \cspinlock.}
\label{fig:ug-spinlock}
\footnotesize
\begin{algorithmic}[1]
\Procedure{Lock}{$L$}
  \State $\mathit{tried} \gets$ \textbf{false}
  \renewcommand{\algorithmicloop}{\textbf{loop}}%
  \Loop
    \State $c \gets$ \Call{CurrentVCPU}{\,}; $\mathit{ttp} \gets A[c] - (\mathit{now} - t_{\mathit{res}}[c])$
    \If{\textbf{not} $\mathit{tried}$ \textbf{and} $\mathit{Cap}[c] < 90\%$ \textbf{and} $\mathit{ttp} < L.c_{\min} + \delta$}
      \State \Call{MigrateSyscall}{\,}; $\mathit{tried} \gets$ \textbf{true} \Comment{\lrm}
    \EndIf
    \If{\Call{TryAcquire}{$L$}} \textbf{break} \EndIf
    \State $t \gets L.t_s$ \Comment{holder vitals, read once}
    \If{$t \neq 0$ \textbf{and} $\mathit{now}-t > L.c_{\min} + \tau_w$}
      \State \Call{FutexWait}{$L$} \Comment{sleep; vCPU stays usable}
    \Else\ \Call{Pause}{\,}
    \EndIf
  \EndLoop
  \renewcommand{\algorithmicloop}{\textbf{loop}}%
  \State $L.t_s \gets \mathit{now}$ \Comment{stamp CS start}
\EndProcedure
\Procedure{Unlock}{$L$}
  \State $L.c_{\min} \gets \min(L.c_{\min},\, \mathit{now}-L.t_s)$; $L.t_s \gets 0$
  \State \Call{Release}{$L$}
  \If{$L$ has sleepers}
    \State \Call{FutexWake}{$L$, 2} \Comment{wake up to two sleepers}
  \EndIf
\EndProcedure
\end{algorithmic}
\end{algorithm}
 
\noindent \textbf{\lrm in user space.} A user-level waiter, unlike a queued
kernel waiter, holds nothing and stays preemptible while it spins, so it checks
the capacity and time-left gates inside its spin loop, just before each
acquisition attempt, computing $\mathit{TTP}$ from the shared values and a
fresh TSC reading. No wait remains at that point, so the gate needs no
allowance: the thread migrates when $\mathit{TTP} < c_{\min} + \delta$. Without
a queue, a preempted waiter blocks no one, so there is no LWP to prevent. The
thread issues the migration system call, in which the kernel applies the
concurrency cap and picks the destination as in \S\ref{sec:design:lrm}, at
most once per lock request, so a refused request does not repeat on every
spin. \smallskip

\noindent \textbf{\lwh in user space.} Early halt carries over, with sleeping in
place of halting, and without a queue it applies to every waiter: each checks
the holder vitals as it spins. The holder stamps its critical-section start
$t_s$ in the lock word's cache line, which every waiter already spins on, so
reading it adds no traffic; on release, it updates $c_{\min}$ and clears $t_s$,
so no waiter reads a stale stamp. Lock skip
and lock steal are unnecessary, because a free lock goes to whichever running
thread claims it first. A waiter that finds the holder paused sleeps with
\texttt{futex\_wait}~\cite{franke2002fuss}, leaving its vCPU free for other
threads, and the releaser wakes two sleepers with \texttt{futex\_wake}. Waking
all would, if the new holder is itself preempted, only send the rest back to
sleep; waking one would let a single sleeper whose vCPU is preempted leave the lock free with no one to claim it, and two such preemptions at once are far less likely.
 
\section{Evaluation}
\label{sec:eval}
 
\noindent \textbf{Objectives.} We first check that the generic vitals give
\vcap accurate preemption statistics~(\S\ref{sec:eval:vitals}). We then
measure how much waiting cost \lrm saves by preventing LHP and LWP, and what
its migrations cost~(\S\ref{sec:eval:lrm}); how much \lwh saves
when preemption cannot be prevented~(\S\ref{sec:eval:lwh}); and how sensitive
\lwh is to its staleness threshold~(\S\ref{sec:eval:sens}). Next, we examine
how the gains change with CVM size~(\S\ref{sec:eval:size}). Finally, we measure what
\cspinlock costs when there is no LHP or LWP to mitigate~(\S\ref{sec:eval:overhead}). \smallskip

\noindent \textbf{Implementation.} We build \cspinlock on pvqspinlock in
Linux 6.17.13. \lrm hooks the \texttt{raw\_spin\_lock} entry points before the
slow path, while the requester is still preemptible and holds no other
spinlock. For lock skip, the releaser marks a paused waiter as skipped, and that waiter requeues when it resumes. For lock steal, a head
waiter preempted after setting the pending bit~\cite{zijlstra2015pending} would lock newcomers out of a
free lock, so its successor clears that bit with a \texttt{cmpxchg} once the
head's vitals go stale. Generic vitals stamp a per-vCPU TSC heartbeat on every
tick and replace the paravirtual steal clock with tick-gap steal, net of idle
time. \vcap runs in user space, reading these statistics through procfs and
writing back each vCPU's capacity and active period. extend-sched marks its
critical sections in \rseq, which a stock kernel ignores, so we port the \rseq
time-slice extension~\cite{lwn-deferred-sched}, shielding holders from the guest scheduler. \cspinlock adds about 4.5K lines to the kernel and
450 to extend-sched. Table~\ref{tab:params} lists its parameters;
\S\ref{sec:design} explains how we set them, and \S\ref{sec:eval:sens}
evaluates $\tau_w$.

\begin{table}[h]
\setlength{\abovecaptionskip}{3pt}
\setlength{\belowcaptionskip}{0pt}
\setlength{\tabcolsep}{3.5pt}
\setlength{\heavyrulewidth}{0.8pt}
\setlength{\lightrulewidth}{0.5pt}
\centering
\footnotesize
\caption{\cspinlock parameters used in the evaluation.}
\label{tab:params}
\begin{tabular}{l l l}
\toprule
\textbf{Parameter} & \textbf{Value} & \textbf{Used by} \\
\midrule
Capacity gate                       & 90\% of a core        & \lrm \\
Wait allowance $w$                  & 1.5\,ms (spin budget) & \lrm \\
Safety margin $\delta$              & 1\,ms                 & \lrm \\
Destination wakeup allowance        & 1.5\,ms               & \lrm \\
Concurrent-migration cap            & half the vCPUs        & \lrm \\
\vcap sampling                      & 100\,ms every 2\,s    & \lrm \\
Scheduler tick period $T$           & 1\,ms                 & generic vitals \\
Waiter staleness threshold $\tau_w$ & $150\,\mu\text{s}$         & \lwh \\
Holder staleness threshold $\tau_h$ & $c_{\min} + \tau_w$   & \lwh \\
Stamp and check interval            & 128 spin iterations   & \lwh \\
Skip bound                          & 4 waiters per release & \lwh \\
Spin budget before halting          & $2^{15}$ iterations   & \lwh \\
Sleepers woken per release          & up to 2               & user-level \lwh \\
\bottomrule
\end{tabular}
\end{table}

\noindent \textbf{Testbed.} We use KVM~\cite{kivity2007kvm} to run TDs on
a server with two 36-core Intel Xeon Gold 6554S sockets, and SEV-SNP CVMs
on a server with one 32-core AMD EPYC 9354P socket. Hosts and guests run Linux
6.17.13 with hyperthreading disabled and pvqspinlock enabled. Each vCPU is
pinned to its own core, so a core is shared only by vCPUs of different CVMs,
which keeps each contention level the same across runs and lock
configurations. Unless stated otherwise, the tested CVM is a 16-vCPU TD pinned
to 16 cores of one socket, and a second 16-vCPU TD pinned to the same cores
runs sysbench~\cite{sysbench} with 4, 8, or 16 threads, keeping that many of
its vCPUs busy. We call these \textit{low}, \textit{moderate}, and
\textit{high} contention. \smallskip
 
\noindent \textbf{Baselines.} The baseline is pvqspinlock; we omit the TAS
fallback, which pvqspinlock matches or outperforms
(Figure~\ref{fig:pv-throughput}). For extend-sched, the baseline is its
original user-level spinlock on a pvqspinlock kernel, and \cspinlock is the
extension in Algorithm~\ref{fig:ug-spinlock} on a \cspinlock kernel. We report
Intel TDX results, where the guest has no preemption hints at all. 
SEV-SNP guests still receive host-written steal time and a preempted flag,
which pvqspinlock uses but a CVM cannot trust~(\S\ref{sec: bg-blind}); we
therefore use SEV-SNP only in \S\ref{sec: bg-experiments}. \smallskip
  
\noindent \textbf{Metrics.} We use the workloads in
Table~\ref{tab:workloads} and normalize performance to the baseline, so higher
is better. We report \textit{waiting cost}, the CPU time threads spend in the
lock slow path waiting for locks: spin time plus the time spent halting and
waking vCPUs, but not the time a vCPU stays halted, which costs no cycles. 
The \textit{net
saving} is the percentage by which \cspinlock reduces the waiting cost relative
to pvqspinlock. We compare waiting cost over the same work. A workload that
reports execution time does the same work under every lock, so we compare its
waiting cost directly. A workload that reports throughput does more work in a
fixed time under a faster lock, so we first scale pvqspinlock's waiting cost
$W_{\mathrm{pvq}}$ to \cspinlock's work as
$W_{\mathrm{pvq}} \cdot T_{\mathrm{G}}/T_{\mathrm{pvq}}$, where $T$ is
throughput. Each experiment has one warm-up run and ten measured runs; we
report the mean, except for vips, whose run time varies widely across runs, so
we report its median. We average normalized results across workloads with the
geometric mean.

\begin{table}[h]
\setlength{\abovecaptionskip}{3pt}
\setlength{\belowcaptionskip}{0pt}
\setlength{\tabcolsep}{2pt}
\setlength{\heavyrulewidth}{0.8pt}
\setlength{\lightrulewidth}{0.5pt}
\centering
\footnotesize
\caption{Workloads, their spinlock request rates, and the percentage of their
lock-requesting threads that \lrm can migrate (Migr.).}
\label{tab:workloads}
\begin{tabular}{@{}l l r r@{}}
\toprule
\textbf{Workload} & \textbf{Description} & \textbf{Rate} (M/s) & \textbf{Migr.} (\%) \\
\midrule
hackbench     & Scheduler stress via messaging~\cite{hackbench}          & 10.6 & 98.9 \\
ebizzy        & Web-server memory operations~\cite{ebizzy}               & 5.4 & 99.1 \\
extend-sched  & User-level spinlock benchmark~\cite{lwn-rseq-microbench} & 1.3 & 90.2 \\
dedup         & Data deduplication (PARSEC~\cite{bienia2008parsec})      & 1.2 & 98.5 \\
vips          & Image processing (PARSEC)                                & 0.4 & 94.1 \\
\bottomrule
\end{tabular}
\end{table}
 
\subsection{Accuracy of Generic Vitals}
\label{sec:eval:vitals}

We run the tested TD under moderate contention with \vcap and 16-thread ebizzy,
so its vCPUs receive asymmetric shares of their cores. The vitals depend only on
the TSC, which AMD SEV-SNP secures in the same way~\cite{amdapm}, so we expect the
same accuracy there. \vcap needs only aggregates from the generic
vitals: the number of preemptions and the total preempted time in each sampling
period, from which it derives the vCPU's capacity and its average active period
for the EWMA. We compare both with the host's accounting. As generic vitals
ignore preemptions shorter than a tick by design~(\S\ref{sec:design:vitals}),
we count only host deschedules of at least one tick, from a histogram of
deschedule lengths at the \texttt{sched\_switch} tracepoint~\cite{ftrace}.
Generic vitals count 98\% of these deschedules, and the preempted time they
report is within 5.6\% of the runqueue wait reported by
schedstat~\cite{schedstat}; deschedules shorter than a tick account for only
0.02\% of that wait. Holder and waiter vitals need no separate accuracy
test: a mark compares a TSC stamp with the current TSC, so whether a stall has
exceeded $\tau_w$ is exact rather than estimated. What remains is whether
halting at that point pays off, which depends on $\tau_w$ and which we evaluate
directly through its effect on waiting cost and performance~(\S\ref{sec:eval:sens}).

\subsection{Preventing LHP and LWP with \lrm}
\label{sec:eval:lrm}
 
\begin{figure}[h]
\setlength{\abovecaptionskip}{5pt}
\setlength{\belowcaptionskip}{0pt}
\centering
\includegraphics[width=0.9\columnwidth]{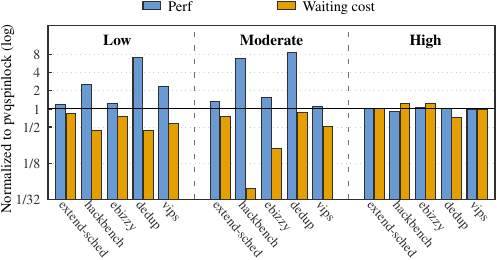}
\caption{\lrm alone under three contention levels: performance and waiting cost, normalized to pvqspinlock.}
\label{fig:eval-lrm}
\end{figure}

To isolate \lrm, we add it alone to pvqspinlock, keeping pvqspinlock's stock
waiter behavior. We run five lock-intensive workloads, including extend-sched,
under the three contention levels and report performance and waiting cost,
both normalized to pvqspinlock (Figure~\ref{fig:eval-lrm}). Under low and
moderate contention, \lrm raises performance by 2.3$\times$ and 2.7$\times$ on
average and cuts waiting cost by 41\% and 68\%. Under low contention, only
four vCPUs share their cores, so there is less LHP and LWP to prevent. Under
moderate contention, both are frequent, but healthy vCPUs remain available as
destinations, so this is where \lrm helps most. Under high contention, every
vCPU shares its core with a busy one, so an at-risk requester often finds no
destination, or lands on a vCPU that is itself preempted soon; \lrm then
changes neither performance nor waiting cost by more than 2\% on average, and
\lwh does most of the work~(\S\ref{sec:eval:lwh}). For the user-level
spinlock, extend-sched gains 20\% and 31\% under low and moderate contention,
with 17\% and 26\% less waiting cost. \smallskip

\noindent \textbf{Migration cost and benefit.} Table~\ref{tab:migcost} weighs
what \lrm spends on migration against the spin time it saves under moderate
contention, using ebizzy and extend-sched as examples of kernel and user-level
spinlock workloads. The cost is the total time spent descheduling requesters
and enqueuing them on their destinations, about 8\,$\mu$s per migration; for
extend-sched, each system call that requests migration adds 0.7\,$\mu$s. The
delay is the average time a migrated thread waits before it runs on its
destination. The return is large: the cost, system calls included, is 1/12 of
the saved spin time for ebizzy and 1/289 for extend-sched. The delay, 601\,$\mu$s
for ebizzy and 1.6\,ms for extend-sched, is longer because the migrated thread
waits in its destination's run queue, for extend-sched behind other
extend-sched threads. Only the migrated thread waits, however: it has not yet
requested the lock, so it holds up no one, and then competes for the lock from
a vCPU likely to keep running.

\begin{table}[h]
\setlength{\abovecaptionskip}{5pt}
\setlength{\belowcaptionskip}{0pt}
\setlength{\tabcolsep}{3.5pt}
\setlength{\heavyrulewidth}{0.8pt}
\setlength{\lightrulewidth}{0.5pt}
\centering
\footnotesize
\caption{Cost and benefit of \lrm's migrations.}
\label{tab:migcost}
\begin{tabular}{l c c c c c c}
\toprule
\textbf{Workload} & \textbf{Migr.} & \textbf{Cost} & \textbf{Delay} &
\textbf{Syscall} & \textbf{Saved} & \textbf{(Cost)/} \\
& (K) & (ms) & ($\mu$s) & ($\mu$s) & (s) & \textbf{saved} \\
\midrule
ebizzy       & 16.1 & 127 & 601  & n/a   & 1.56  & 1/12  \\
extend-sched & 10.3 & 78  & 1631 & 0.692 & 25.04 & 1/289 \\
\bottomrule
\end{tabular}
\end{table}
 
\subsection{Reducing Wasted Spinning with \lwh}
\label{sec:eval:lwh}

\begin{figure}[h]
\setlength{\abovecaptionskip}{5pt}
\setlength{\belowcaptionskip}{0pt}
\centering
\includegraphics[width=0.8\columnwidth]{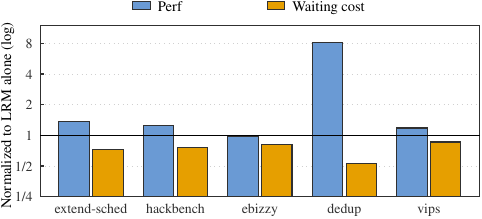}
\caption{\cspinlock (\lrm plus \lwh) under high contention: performance and waiting cost, normalized to \lrm alone.}
\label{fig:eval-lwh}
\end{figure}

Under high contention, \lrm is less likely to find a healthy destination, so
holders and waiters are still preempted and \lwh must limit the damage. We add
\lwh to \lrm, which completes \cspinlock, and normalize performance and waiting
cost to \lrm alone (Figure~\ref{fig:eval-lwh}). \lwh cuts waiting cost on every
workload, by 27\% on average, and raises performance by 18\% to 38\% on
extend-sched, hackbench, and vips. On dedup, performance rises 8.1$\times$, as
\lwh also removes stalls that waiting cost does not count: with stock waiters,
a lock handed to a paused waiter sits idle until that vCPU runs again, and the
waiters behind it halt; lock skip and lock steal let a running waiter take the
lock instead. On ebizzy, performance stays within 2\% of \lrm alone, as the
saved spin is offset by the wakeup delays that early halt adds~(\S\ref{sec:eval:sens}).
For extend-sched, only early halt applies, since a queue-less user lock needs
neither skip nor steal~(\S\ref{sec:design:user}); it alone cuts waiting cost
by 27\% and raises performance by 38\%.

\begin{figure}[h]
\setlength{\abovecaptionskip}{5pt}
\setlength{\belowcaptionskip}{0pt}
\centering
\includegraphics[width=1\columnwidth]{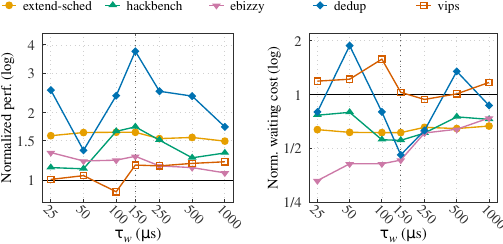}
\caption{Sensitivity to the staleness threshold $\tau_w$ under high contention:
performance (left) and waiting cost (right), normalized to pvqspinlock.}
\label{fig:eval-sens}
\end{figure}

\begin{figure*}[h]
\setlength{\abovecaptionskip}{5pt}
\setlength{\belowcaptionskip}{0pt}
\centering
\includegraphics[width=1\textwidth]{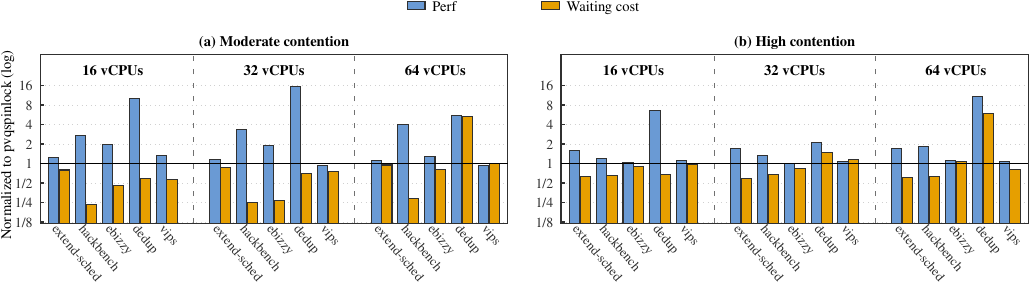}
\caption{\cspinlock in 16-, 32-, and 64-vCPU TDs under (a) moderate and (b)
high contention: performance and waiting cost, normalized to pvqspinlock.}
\label{fig:eval-size}
\end{figure*}
 
\subsection{Sensitivity to the Staleness Threshold}
\label{sec:eval:sens}
 
We sweep $\tau_w$ from 25\,$\mu$s to 1\,ms on the five workloads under high
contention, where \lwh does most of the work, with the other parameters as in
Table~\ref{tab:params}. Figure~\ref{fig:eval-sens} normalizes performance and
waiting cost to pvqspinlock. Since waiting cost counts halts and wakeups, a halt
lowers it only if it saves more spin than it costs; the wakeup delay costs no
cycles and shows only in performance. Both metrics are best at the $\tau_w$ we
use, 150\,$\mu$s, where \cspinlock averages 1.74$\times$ pvqspinlock's
performance with 41\% less waiting cost, bearing out the trade-off
in~\S\ref{sec:design:vitals}. Below 150\,$\mu$s, more halts land on short stalls
and pay a halt, wakeup, and wakeup delay that pvqspinlock avoids by spinning, so
the average gain falls to 1.26--1.48$\times$ and the waiting cost cut shrinks to 14–31\%. Above it, few halts are wasted, but waiters halt
later and less spin is left to save: at 0.5 and 1\,ms, the gain is 1.44$\times$
and 1.35$\times$ and the waiting cost cut 16\% and 18\%.

\subsection{Scaling with CVM Size}
\label{sec:eval:size}
 
We co-locate two TDs of the same size, 16, 32, or 64 vCPUs, on the same cores;
the second runs sysbench with half as many threads as vCPUs (moderate
contention) or as many (high contention), and the 64-vCPU TDs span both
sockets. Figure~\ref{fig:eval-size} shows that \cspinlock 
stays effective in larger CVMs. Under moderate
contention, it improves performance by 2.45$\times$, 2.56$\times$, and
1.98$\times$ on average with 16, 32, and 64 vCPUs (up to 9.97$\times$,
15.6$\times$, and 5.52$\times$), and cuts the waiting cost by 51\% and 50\% with
16 and 32 vCPUs, while it is 3\% higher with 64. Under high contention, the
gains are 1.69$\times$, 1.40$\times$, and 2.09$\times$ (up to 6.55$\times$,
2.14$\times$, and 10.9$\times$), with the waiting cost 24\% and 11\% lower with
16 and 32 vCPUs and 14\% higher with 64. Both increases come from dedup alone:
without it, the waiting cost falls by 22\% to 54\% in every setting. 
At 64 vCPUs, dedup runs 5.5$\times$ and
10.9$\times$ faster, yet its waiting cost rises 5.3$\times$ and 5.9$\times$: no
longer stalled behind preempted holders, many more of its threads run at once
and contend for the same locks, in short waits that are spun rather than halted
and thus counted. The gains also follow lock intensity: hackbench and dedup gain
the most, while vips, which takes locks least often, stays within
0.94--1.33$\times$. The user-level lock scales like the kernel locks:
extend-sched gains 1.11--1.26$\times$ under moderate and 1.59--1.71$\times$
under high contention.
 
\subsection{Overhead}
\label{sec:eval:overhead}
 
\begin{figure}[h]
\setlength{\abovecaptionskip}{5pt}
\setlength{\belowcaptionskip}{0pt}
\centering
\includegraphics[width=0.85\columnwidth]{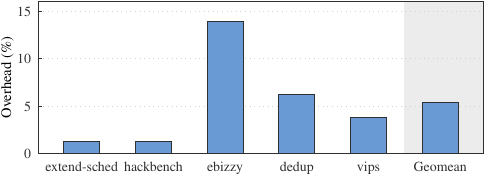}
\caption{Overhead of \cspinlock in a dedicated 16-vCPU TD without contention,
relative to pvqspinlock.}
\label{fig:eval-overhead}
\end{figure}

To measure \cspinlock's overhead, we run the workloads under \cspinlock and
pvqspinlock in a 16-vCPU TD on dedicated cores. No vCPU is preempted, so there
is no LHP or LWP to fix. As expected, \cspinlock never acts in this setting: it
performs no migrations, early halts, or lock skips. It still adds overhead,
because two parts stay active. First, \vcap periodically runs a probe thread on
every vCPU. Second, the TSC stamping behind the vCPU vitals still costs a few
instructions. \cspinlock runs
4.7\% slower than pvqspinlock on average (Figure~\ref{fig:eval-overhead}):
about 1\% for hackbench and extend-sched, 4\% for vips, 6\% for dedup, and
10\% for ebizzy. ebizzy pays the most because its threads allocate and free
memory constantly and contend for the same memory-management locks even when
no vCPU is preempted. Many of its acquisitions thus take the slow path, where
\cspinlock's stamps and checks lie on the serial handoff from one holder to the
nex. This stamping cost is easy to avoid:
while the generic vitals detect no preemption, waiter and holder stamping can be
turned off, since no waiter or holder can be paused. In our test, doing so
lowers ebizzy's overhead to 5.5\%.

\section{Discussion}
\label{sec:discussion}

\noindent \textbf{Threat model.} The host controls vCPU scheduling and may
behave arbitrarily; \cspinlock trusts only the CVM's secure TSC. It targets
performance, not availability, which a host can always deny. Its vitals steer
only performance decisions, never mutual exclusion, and lock skip is bounded.
Even if a hostile host shapes preemptions to mislead the predictor, the guest
neither breaks the lock nor starves waiters, and at worst falls back to
pvqspinlock. Finally, \cspinlock reveals no lock state beyond the halts any
halt-based lock already exposes. \smallskip

\noindent \textbf{Limitations.} \lrm cannot move threads pinned to a vCPU, so
fully pinned workloads get only \lwh's benefit. Next to a bursty
co-runner, the predicted time to preemption may fall short, letting LHP and LWP
through, which \lwh mitigates. Finally, \cspinlock modifies the guest
kernel, which rules out commercial OSes, and its user-level extension requires
source changes; building the extension into a threading library's spinlocks
would let applications benefit unchanged. \smallskip

\noindent \textbf{Comparison and integration.} We compare \cspinlock only with
pvqspinlock, the lock CVMs run today. Host-side remedies serve traditional
VMs, where host help is available and trusted, so a head-to-head comparison
would say little. Two integrations, however, are promising. In traditional
VMs, paravirtual designs could adopt \lrm and \lwh by feeding them
host-provided scheduling information. In CVMs, the vitals could replace
\texttt{vcpu\_is\_preempted} in the optimistic spinning~\cite{osq-lock-src} of
Linux's sleeping locks~\cite{mutex-src, rwsem-src}. \smallskip

\noindent \textbf{Isolating the gain.} \vcap's estimates feed only \lrm; the
guest scheduler never sees them. All gains thus come from \cspinlock itself,
and the scheduler still suffers the vCPU abstraction mismatch that
vSched~\cite{guo2025optimizing} addresses.
\section{Related Work}
\label{sec:related}

\noindent \textbf{Host-side optimizations.} Most remedies for LHP and LWP
enlist the host in three ways. The first changes host scheduling.
Co-scheduling runs a VM's vCPUs together so that no holder or waiter is
preempted alone~\cite{sukwong2011cosched, weng2011dynamic, kim2013demand}, but it causes inefficiency and unfairness in CPU usage. The second relies on hardware spin detection with refinements for when to trap and whom to run next~\cite{shan2016apples, ishiguro2023revisiting}. However, in CVMs this hardware assist is blind or
disabled. The third
relies on paravirtual cooperation. For example, eCS tells the host when a vCPU
is inside a critical section so that the host delays its
preemption~\cite{ecs-atc18}, and I-Spinlock exposes each vCPU's remaining time
slice so that a thread takes a lock only if it can release it in
time~\cite{ispinlock-eurosys17}. A CVM cannot trust such hints, and announcing
its lock state hands the host a timing signal~\cite{wilke2024tdxdown,
schluter2024heckler}. In contrast, \cspinlock works entirely inside the CVM by inferring vCPU preemption with the secure TSC. Conversely, \lrm and \lwh would also work in traditional VMs, fed
by scheduling information from the host. \smallskip

\noindent \textbf{Spinlock optimizations.} Most lock redesigns target cache
contention. Queue locks such as MCS~\cite{mellorcrummey1991mcs} and Linux's
qspinlock~\cite{qspinlock} let each waiter spin on its own cache line.
NUMA-aware locks such as cohort locks~\cite{dice2012cohort} and
ShflLock~\cite{kashyap2019shfllock} reorder waiters to keep the lock and its
data within a socket. Delegation locks such as ffwd~\cite{roghanchi2017ffwd}
and TCLocks~\cite{gupta2023tclocks} ship critical sections to a combiner, so the
shared data stays in one cache. These designs improve scalability but do not consider preemption. A few designs do.
Time-published locks~\cite{he2005tplocks}
judge a lock holder or waiter preempted when its published timestamp goes
stale, and Rostedt's deferred preemption~\cite{lwn-deferred-sched} lets a
thread briefly postpone preemption inside a critical section. 
Both, however, target user-level
threads preempted by the OS. \cspinlock adapts timestamp publishing 
to vCPU preemption in CVMs through its
waiter and holder vitals. Its user-level extension integrates deferred
preemption, which shields a lock holder from the guest scheduler, while \lrm
shields it from the host. Preemptable ticket
spinlocks~\cite{ouyang2013preemptable} and opportunistic
spinlocks~\cite{kashyap2016opportunistic} adapt ticket locks to VMs from
inside the guest, but only guess at preemption from timeouts or queue
distance; \cspinlock measures it with vCPU vitals and, with \lrm, also
prevents it. \smallskip

\noindent \textbf{Guest-side inference.} Cloud tenants often infer hidden
host-side information through timing to guide in-guest optimizations.
CacheInspector~\cite{song2021cacheinspector} and CacheX~\cite{tofigh2025cachex}
recover the cache resources a VM actually receives,
vMitosis~\cite{panwar2021vmitosis} recovers the host's NUMA topology, and
vSched~\cite{guo2025optimizing} recovers each vCPU's capacity and activity,
all from guest-observable behavior. These approaches suit
multi-cloud deployments, where modifying diverse, proprietary hypervisors is
impractical. \cspinlock's vCPU vitals follow the same philosophy and, built
on the trusted TSC, extend it to CVMs, enabling in-guest spinlock
optimization for CVMs.
\section{Conclusion and Future Work}
\label{sec:conclusion}
 
Confidential VMs take away the hardware spin detection and paravirtual hints
that virtualized systems have long relied on against LHP and LWP. \cspinlock
shows that a guest can mitigate both on its own. From the secure TSC alone, it
derives vCPU vitals that tell when a lock holder or waiter is paused and how
soon a vCPU will be preempted. \lrm uses them to move lock requesters off
dying vCPUs, and \lwh stops waiters from spinning in vain, for kernel and
user-level spinlocks alike. Across diverse workloads, CVM sizes, and levels of
contention, \cspinlock effectively reduces the waiting cost
and improves performance.
 
Several directions remain. First, spinlocks are not the only guest waits that
a preempted vCPU stalls: a CPU that sends a TLB-shootdown IPI spins until every
target acknowledges it, including one the host has preempted. The vitals could
tell such waits when to stop spinning. Second, the guest scheduler could use \vcap's estimates beyond lock
requesters, placing threads by each vCPU's capacity and time left. Third, we
plan to evaluate \cspinlock on AMD SEV-SNP, whose Secure TSC offers the same
trusted clock, to pursue the integrations in \S\ref{sec:discussion}, and to
build the user-level extension into a threading library so that unmodified
applications benefit.

\bibliographystyle{ACM-Reference-Format}
\bibliography{references}

\end{document}